\documentclass[aps,prl,reprint,superscriptaddress,nofootinbib,floatfix]{revtex4-2}

\usepackage{fullpage,epsf,amssymb,amsthm,amsfonts,amsmath,latexsym,array,graphicx,extarrows,mathtools,mathstyle,mathrsfs,slashed,amsbsy,csquotes,accents}

\usepackage{hhline}
\usepackage{enumitem}
\usepackage{tikz}
\usepackage{color}

\newcommand{\etaTP}{\eta^{\mathrm{1\,loop}}_{\mathrm{\,TP}}}
\newcommand{\etaBW}{\eta^{\mathrm{1\,loop}}_{\mathrm{\,BW}}}

\begin{document}
    
\title{Shear viscosity of a weakly-interacting thermal medium} 

\author{Mark G. Alford}
\affiliation{Department of Physics, Washington University in St.~Louis, St.~Louis, MO 63130, USA}
\author{Passant Ali}
\author{Peter Lowdon}
\author{Owe Philipsen}
\affiliation{Institut f\"{u}r Theoretische Physik, Goethe-Universit\"{a}t, Max-von-Laue-Str.~1,  60438 Frankfurt am Main, Germany}

\begin{abstract}
\noindent
The shear viscosity $\eta$ is an important observable that characterises physical systems in and close to thermal equilibrium. We calculate the leading contribution to $\eta$ for a weakly-interacting massive scalar theory using thermoparticle perturbation theory, where the asymptotic scattering states are stable but thermally damped excitations, in contrast to the non-interacting states in the standard approach. We use lattice data to extract the thermoparticle damping and show that the corresponding scattering states, upon which $\eta$ crucially depends, are consistent with the simulations.
\end{abstract}

\maketitle

\noindent
{\bf{\textit{Introduction}}} \\
\noindent
The shear viscosity $\eta$ describes the resistiveness of a fluid to sheared flow and is an important observable for understanding the thermal characteristics of numerous physical phenomena, from heavy-ion collisions, to the evolution of the early universe. Historically, investigations of $\eta$ have been performed using a variety of different techniques, including perturbation theory~\cite{Hosoya:1983id,Jeon:1992kk,Jeon:1994if,Jeon:1995zm,Wang:2002nba,Arnold:2000dr,Arnold:2003zc,Ghiglieri:2018dib}, lattice simulations~\cite{Nakamura:2004sy,Meyer:2007ic,Meyer:2011gj,Astrakhantsev:2017nrs,Borsanyi:2018srz}, large-$N$ expansions~\cite{Aarts:2004sd,Romatschke:2021imm}, and functional methods such as the functional renormalisation group and Dyson-Schwinger equations~\cite{Haas:2013hpa,Christiansen:2014ypa,Stoetzel:2025xvw}. In this work we establish a new framework for computing $\eta$ in weakly-interacting regimes in finite-temperature ($T>0$) scalar quantum field theories (QFTs). 

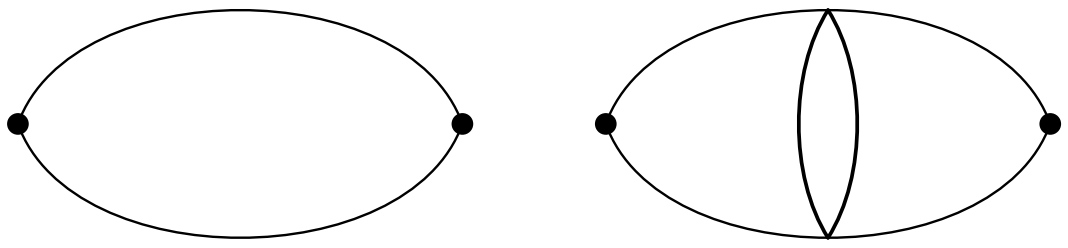
\begin{figure}[t]
\begin{center}
\begin{tikzpicture}[line cap=round,line join=round,scale=0.6]
  \path[use as bounding box] (0,0) rectangle (6.3,3.35);
  \draw[line width=0.45pt]
    (0.7,1.675)
    .. controls (1.3,3.348) and (5,3.348) .. (5.6,1.675)
    .. controls (5,0.002) and (1.3,0.002) .. cycle;
  \fill (0.7,1.675) circle[radius=3.4pt];
  \fill (5.6,1.675) circle[radius=3.4pt];
\end{tikzpicture}
\begin{tikzpicture}[line cap=round,line join=round,scale=0.6]
  \path[use as bounding box] (0,0) rectangle (6.3,3.35);
  \draw[line width=0.45pt]
    (0.7,1.675)
    .. controls (1.3,3.348) and (5,3.348) .. (5.6,1.675)
    .. controls (5,0.002) and (1.3,0.002) .. cycle;
  \draw[line width=0.7pt]
    (3.15,2.93)
    .. controls (2.72,2.25) and (2.72,1.10) .. (3.15,0.42);
  \draw[line width=0.7pt]
    (3.15,2.93)
    .. controls (3.58,2.25) and (3.58,1.10) .. (3.15,0.42);
  \fill (0.7,1.675) circle[radius=3.4pt];
  \fill (5.6,1.675) circle[radius=3.4pt];
\end{tikzpicture}
\end{center}
\caption{The one-loop (left) and ``eye" (right) contributions to the thermal commutator $\rho_{\pi\pi}(\omega,\vec p)$, from which the shear viscosity is obtained via Eq.~\eqref{Kubo:shear}.}
\label{diagrams}
\end{figure}

In order to describe the context of this framework, and the subsequent results, we first provide a brief outline of the standard perturbative approach. Given a real scalar QFT, $\eta$ can be computed via the Kubo relation~\cite{Kubo:1957mj} 
\begin{align}
\eta = \frac{1}{20} \lim_{\omega \rightarrow 0}\lim_{\vec{p} \rightarrow 0}\frac{d \rho_{\pi\pi}(\omega, \vec{p})}{d \omega},
\label{Kubo:shear}
\end{align} 
where $\rho_{\pi\pi}(\omega, \vec{p})$ is the Fourier transform of the thermal commutator $\langle \left[\pi^{ij}(x),\pi_{ij}(y)\right]\rangle_{\beta}$, and $\pi^{ij}$ is the traceless component of the spatial energy-momentum tensor, which has the form\footnote{The structure of $\pi^{ij}$ is independent of the specific interactions in the theory.}  
\begin{align}
\pi^{ij}= T^{ij} {-} \frac{1}{3}g^{ij}T^{k}_{\ k} = (\partial^{i}\phi)(\partial^{j}\phi) - \frac{1}{3}g^{ij}(\partial^{k}\phi)(\partial_{k}\phi). 
\end{align}
Given these relations, $\eta$ can be computed perturbatively either
in the real-time formalism, via a diagrammatic expansion of the commutator $\langle \left[\pi^{ij}(x),\pi_{ij}(y)\right]\rangle_{\beta}$, or in imaginary time, by determining the discontinuity of the propagator $\langle T\left\{\pi^{ij}(x)\pi_{ij}(y)\right\}\rangle_{\beta}$ across the real energy axis~\cite{Hosoya:1983id,Jeon:1992kk,Jeon:1994if,Jeon:1995zm,Wang:2002nba}.  In the imaginary-time formalism the leading contribution is the one-loop diagram shown on the left of Fig.~\ref{diagrams}.  In $\phi^4$ theory, which is the model we focus on in this work, the standard perturbative approach uses free-field propagators to
evaluate the diagram. This yields the one-loop momentum-space thermal commutator at vanishing spatial momentum~\cite{Aarts:2002cc},
\begin{align}
\rho_{\pi\pi}(\omega, \vec{p}=0) &=  \epsilon(\omega)\theta(\omega^{2}-4m^{2}) \nonumber \\
& \quad  \times \frac{\left(\omega^{2}-4m^{2} \right)^{\frac{5}{2}}}{96\pi \omega} \coth\Bigl(\frac{\beta \omega}{4}\Bigr).
\label{leading}  
\end{align}
Since $\rho_{\pi\pi}(\omega, \vec{p}=0)$ explicitly vanishes for $|\omega|<2m$, it follows from Eq.~\eqref{Kubo:shear} that $\eta=0$ at one-loop order.

Continuing to higher loops, one immediately encounters diagrams which result in divergent contributions to $\eta$ such as the eye diagram 
on the right in Fig.~\ref{diagrams}. This occurs because the free-field propagators have real poles that introduce a singular dependence on the external energy $\omega$~\cite{Jeon:1992kk}, and more generally lead to pathologies such as pinch singularities in the real-time formalism, and infrared divergences in massless theories. This reflects the fundamental inconsistency of perturbation theory based on non-interacting scattering states~\cite{Narnhofer:1983hp,Landsman:1988ta}. In reality, scattering states experience the effects of a thermal medium at all times.

The standard resolution to this problem is to work in terms of effective propagators whose poles are shifted off the real axis by resummed contributions giving them a Breit-Wigner width. Using this approach, and including the infinite set of ladder diagrams that contribute at the same order in the coupling~\cite{Jeon:1994if,Wang:2002nba}, one obtains the leading-order parametric form for $\eta$ in the large-temperature limit $T \gg m$,
\begin{align}
\eta \sim T^{3}/\lambda^{2},
\label{eta:gamma0PT}
\end{align}      
where $\lambda$ is the coupling. It is not surprising that $\eta/T^{3}$ is independent of $T$ when $T \gg m$, since $T$ is then the only relevant scale. At low temperatures $T \ll m$ the shear viscosity is estimated as
\begin{align}
\eta \sim m^{3} (T/m)^{1/2}/\lambda^{2},
\label{eta:gamma0LowT}
\end{align} 
and for intermediate temperatures $T\!\! \sim \!\! m$ it is expected that $\eta$ behaves like Eq.~\eqref{eta:gamma0LowT}, with $m$ replaced by the perturbatively-generated thermal mass $m_{\text{th}} = \sqrt{m^{2} + \mathcal{O}(\lambda T^{2})}$ (see Sec.~IIB of Ref.~\cite{Jeon:1994if}).

\bigskip\noindent
{\bf{\textit{Thermoparticle perturbation theory}}} \\
\noindent
Although the standard approach based on resumming diagrams to generate effective propagators can lead to finite results for physical quantities, it is unsatisfactory because thermal medium effects should be frame dependent, not characterised by a Lorentz-invariant Breit-Wigner width~\cite{Bros:1996mw,Bros:2003zs}.

In Ref.~\cite{Ali:2026ehk} an alternative perturbative framework, \textit{thermoparticle perturbation theory}, was developed in order to resolve these issues. In this framework finite-temperature scattering states are described by damped but stable particle-like excitations, so-called thermoparticles~\cite{Bros:1992ey,Buchholz:1993kp,Bros:1995he,Bros:1996mw,Bros:2001zs,Bros:2003zs} whose propagators form the basis of a consistent finite-temperature perturbative expansion. In contrast to the standard approach, whose propagators contain isolated poles, thermoparticle propagators can have a broader class of complex singularities~\cite{Bros:2003zs}. Studies of lattice $\phi^{4}$ theory~\cite{Lowdon:2024atn,Ali:2026ehk} have found that the propagator is consistent with the form  
\begin{align}
G_{\text{TP}}(k_0,\vec p) =
\frac{-1}{k_{0}^{2}-|\vec{p}|^{2}-m^{2}-2\gamma\sqrt{m^{2}-k_{0}^{2}} -\gamma^{2}}, 
\label{G_TP_0}
\end{align}
where the retarded/advanced propagators are obtained in the limit $k_{0} \rightarrow \omega \pm i \epsilon$, and $m$ is the vacuum mass. The parameter $\gamma$ is a temperature-dependent thermoparticle damping parameter whose size controls the broadening of the state's four-momentum $p$ around the vacuum mass shell $p^{2}=m^{2}$. In the zero-temperature limit $\gamma$ vanishes, and one recovers the vacuum particle propagator. However, when $\gamma>0$ Eq.~\eqref{G_TP_0} no longer has simple poles but branch point singularities arising from the square root in the denominator. 

The singularities at $k_{0}^{2}=m^{2}$ imply that the corresponding spectral function $\rho_{\text{TP}}(\omega,\vec{p})$, which is proportional to the discontinuity across the real-energy axis, has a threshold at $\omega^{2}=m^{2}$, and hence can be written $\rho_{\text{TP}}(\omega,\vec{p}) = \theta(\omega^{2}-m^{2})\varrho(\omega,\vec{p})$. 
This is because the propagator in Eq.~\eqref{G_TP_0} expresses the broadening of a single particle excitation into a thermoparticle via interactions with the thermal medium, and creating such an excitation requires an energy of at least the vacuum mass $m$. In general, the spectral function will also include multiparticle states and collective modes that contribute spectral weight below the mass threshold, but analyses of non-perturbative lattice correlators agree well with Eq.~\eqref{G_TP_0} for $T\lesssim m$~\cite{Lowdon:2024atn}.

In thermoparticle perturbation theory the diagrammatic expansion has exactly the same topology as in the standard approach, but using thermoparticle propagators. The intrinsic broadening of the thermoparticle states regulates both the infrared divergences of massless theories and the pinch singularities of the real-time formalism. This broadening, exemplified by the damping parameter $\gamma$ in Eq.~\eqref{G_TP_0}, enters the perturbative calculations already at tree level, with its dependence on the vacuum mass, coupling, and temperature determined non-perturbatively~\cite{Bros:2001zs}. Perturbative renormalisability is also preserved in the thermoparticle framework because the ultraviolet divergences are no more severe than in the vacuum theory~\cite{Ali:2026ehk}.

\bigskip\noindent
{\bf{\textit{Shear viscosity prediction in $\phi^{4}$ theory}}} \\
\noindent
For a thermoparticle propagator with the form in Eq.~\eqref{G_TP_0}, the one-loop contribution to the shear viscosity $\eta$ based on the diagram on the left of Fig.~\ref{diagrams} has been calculated~\cite{Lowdon:2022ird}  
\begin{align}
\etaTP = \frac{T^{4}}{15\pi^{2}\gamma} \, \mathcal{I}_{3}\!\left(  \frac{m}{T}\right) + \frac{T^{2}\gamma}{6\pi^{2}} \, \mathcal{I}_{1}\!\left( \frac{m}{T} \right), 
\label{shear:Dexp}
\end{align}
where the dimensionless function $\mathcal{I}_{N}(R)$ is defined
\begin{align}
&\mathcal{I}_{N}(R) \equiv  \int_{0}^{\infty} \! dQ \frac{Q^{N}}{ e^{\sqrt{Q^{2}+R^{2}}} -1},  
\label{INint} 
\end{align}
and the normalisation factor $\alpha$ introduced in Ref.~\cite{Lowdon:2022ird} is chosen to be unity to be consistent with the propagator definition in Eq.~\eqref{G_TP_0}.

This expression is drastically different from the one-loop result obtained by using free-field propagators in Eq.~\eqref{leading}, which gives $\eta=0$. This is because in thermoparticle perturbation theory the fundamental scattering states themselves contain information about the interaction with the thermal medium~\cite{Bros:2001zs}, and hence thermal effects are present even at the lowest non-trivial order in the perturbative series. As noted in the introduction, the standard approach uses resummed propagators which also give a non-zero prediction for $\eta$ at one-loop order, although this implicitly includes higher-loop diagrams in the resummation~\cite{Jeon:1994if,Aarts:2002cc}. 

We see already from Eq.~\eqref{shear:Dexp} that $\eta$ is highly sensitive to the properties of the damping parameter $\gamma$, in particular its dependence on $m$, $T$, and the coupling strength $\lambda$. In the large-temperature limit both $\mathcal{I}_{1}\!\left( \frac{m}{T} \right)$ and $\mathcal{I}_{3}\!\left( \frac{m}{T} \right)$ approach constants, and since one expects $\gamma \sim T$ when $T \gg m$, it follows from Eq.~\eqref{shear:Dexp} that $\etaTP/T^{3}$ is temperature independent. This is consistent with the parametric result in Eq.~\eqref{eta:gamma0PT}. However, for low and intermediate temperatures the behaviour of $\etaTP$ depends on the non-trivial interplay between $\mathcal{I}_{1}$, $\mathcal{I}_{3}$, and $\gamma$.

\bigskip\noindent
{\bf{\textit{Damping parameter from lattice $\phi^{4}$ theory}}} \\
\noindent
In Ref.~\cite{Ali:2026ehk} it was demonstrated that the thermoparticle damping parameter $\gamma$ can be extracted from lattice correlation function data in $\phi^{4}$ theory. In this case $\phi^4$ theory is defined on a finite spacetime lattice $L_{\tau} \times L^{3}$ with lattice spacing $a>0$, where $L_{\tau}= aN_{\tau}$ and $L=aN_{s}$.
The lattice action is given by $S=a^{4} \!\sum_{x \in \Lambda_{a}} \mathcal{L}(x)$, where
\begin{equation}
\mathcal{L}(x) = \tfrac{1}{2}\sum_{\mu} \Delta_{\mu}^{f}\phi(x)\Delta_{\mu}^{f}\phi(x) + \tfrac{m_{0}^{2}}{2}\phi(x)^{2} +\tfrac{g_{0}}{4!}\phi(x)^{4}.
\label{eq:latact1}
\end{equation}
Here $\Delta_{\mu}^{f}$ is the lattice forward derivative: $\Delta_{\mu}^{f}\phi(x)= \left[\phi(x+a\hat{n}_{\mu})-\phi(x)\right]/a$. In this study we restrict to the symmetric phase of the theory with $m_{0}>0$. Keeping the lattice spacing $a$ small but finite ensures that the theory behaves like an interacting effective theory with negligible discretisation effects~\cite{Montvay:1987us,Montvay:1994cy}, and avoids the potential triviality of the theory in the continuum ($a\rightarrow 0$) limit. 

As detailed in Ref.~\cite{Lowdon:2024atn}, since the lattice $\phi^{4}$ theory data is consistent with the full non-perturbative propagator having the structure in Eq.~\eqref{G_TP_0}, it follows that the propagators of the thermoparticle scattering states must also have this form, which on a discrete lattice is given by
\begin{align}
G^{\text{latt}}_{\text{TP}}(p) &= \biggl(
\sum_{\mu}\frac{4}{a^{2}}\sin^{2}\left(\frac{a p_{\mu}}{2}\right)+m_{0}^{2} \notag\\
 & +2\gamma_{0}\sqrt{m_{0}^{2}+\frac{4}{a^{2}}\sin^{2}\Bigl(\frac{a p_{\tau}}{2}\Bigr)} +\gamma_{0}^{2} \biggr)^{\!-1}\!,
\label{G_TP_phi4}
\end{align}
where the momenta $p_{\mu}$ are restricted to the Brillouin zone $\mathcal{B}_{a}= \{p_{\mu}= \tfrac{2\pi }{aN_{\mu}}k_{\mu}, \, k_{\mu}= 0, \dots, N_{\mu}{-}1 \}$. 

As a comparison we also consider the case where the scattering states have a qualitatively different structure. For this purpose we consider Breit-Wigner-type states, as proposed in Ref.~\cite{Landsman:1988ta}, whose lattice propagators instead have the form
\begin{align}
G^{\text{latt}}_{\text{BW}}(p) = \biggl(&\sum_{\mu}\frac{4}{a^{2}}\sin^{2}\Bigl(\frac{a p_{\mu}}{2}\Bigr)+m_{0}^{2} \notag\\
 & +2\Gamma_{0} \left|\frac{2}{a}\sin\left(\frac{a p_{\tau}}{2}\right) \right| + \Gamma_{0}^{2}\biggr)^{\!-1}\!.
\label{G_BW_phi4}
\end{align}
\noindent
To extract the thermoparticle damping parameter $a\gamma_{0}$ we performed lattice simulations on $16^{3}\times N_{\tau}$ lattices using a range of temporal sizes ($N_{\tau}=2,4,6,8,16$) and mass parameters ($am_{0}=0.16,0.18,0.20,0.22,0.24$), at the fixed lattice bare coupling\footnote{Based on Ref.~\cite{Ali:2026ehk} we chose the lattice bare coupling to be $g_{0}=1.298$, since this was large enough that significant finite-temperature effects could be observed for $N_{\tau} \leq 16$, but small enough that two-loop perturbative calculations were sufficient to extract reliable estimates for $\gamma_{0}$.} $g_{0}=1.298$, and followed the procedure developed in Ref.~\cite{Ali:2026ehk}:

\begin{enumerate}[label=\arabic{enumi}., leftmargin=1.2em]

\item Compute the two-loop lattice perturbative prediction for the spatial correlator $C_{\text{TP}}(z,a\gamma_{0})$ in thermoparticle perturbation theory using a range of different $a\gamma_{0}$ values.

\item Identify the values of $a\gamma_{0}$ for which the perturbative predictions are consistent with the simulated spatial correlator data. 

\item Use the extracted $a\gamma_{0}$ values to compute two-loop predictions of the temporal correlator $C_{\text{TP}}(\tau,a\gamma_{0})$, and compare these with the corresponding temporal lattice data.

\end{enumerate} 
The lattice spatial and temporal correlators are defined: $C(z) =  a^{3}\sum_{\tau,x,y}\langle \phi(\tau,\vec{x})\phi(0)\rangle$, and: $C(\tau) =  a^{3}\sum_{x,y,z}\langle \phi(\tau,\vec{x})\phi(0)\rangle$, respectively. We also extracted the Breit-Wigner width $a\Gamma_{0}$ using the same procedure. The explicit values of $a \gamma_{0}$, $a \Gamma_{0}$ and their corresponding uncertainties are given in the appendix. These uncertainties were determined as the range for which the spatial correlator predictions computed in step~1 were consistent with the lattice data ($\chi^{2}/\text{d.o.f.} \lesssim 1$). 

\begin{figure} 
\centering   
\includegraphics[width=0.47\textwidth]{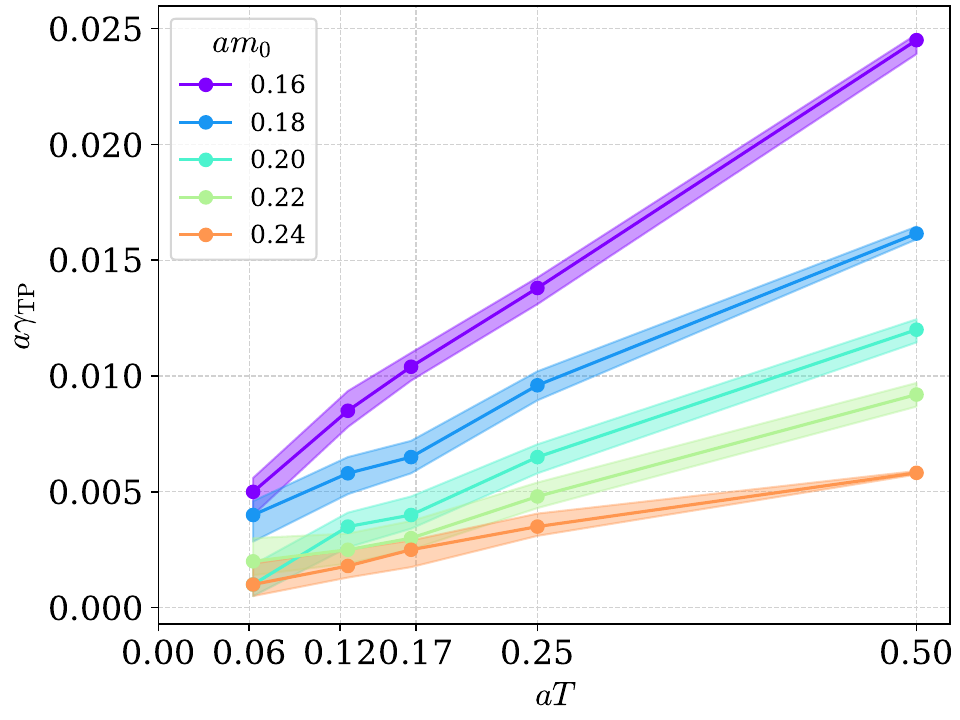}
\caption{Thermoparticle damping parameter $a\gamma_{0}$ as a function of the lattice mass and temperature. The values of $a\gamma_{0}$ at the discrete lattice temperatures are joined together for ease of comparison, and the bands correspond to the uncertainties on $a\gamma_{0}$.}
\label{gammas}
\end{figure}

In Fig.~\ref{gammas} we plot the dependence of $a\gamma_{0}$ on the lattice temperature $T=1/(aN_{\tau})$ and mass $am_{0}$. As observed in Ref.~\cite{Ali:2026ehk}: $a\gamma_{0}$ grows with increasing temperature, rapidly approaching zero at low temperatures, and $a\gamma_{0}$ decreases with increasing mass $am_{0}$. These characteristics are consistent with the fact that $a\gamma_{0}$ captures the medium effects experienced by the asymptotic thermal states, which are more pronounced at higher temperatures, but suppressed when the underlying zero-temperature particle mass is larger. 

In the thermoparticle case we found that the temporal correlator predictions were accurate across the full range of parameter values (see the appendix), which is highly significant given the very small statistical errors on the lattice data ($\lesssim 0.5\%$). By contrast, the Breit-Wigner propagators gave inaccurate predictions of the temporal correlators, especially at relatively low temperatures. Since the perturbative and numerical calculations are performed using the same lattice parameters, any discrepancy is therefore indicative of a deficiency in the perturbative approximation itself. These findings provide further evidence that thermoparticles are the correct scattering states in $\phi^{4}$ theory at finite temperature~\cite{Ali:2026ehk}.

\begin{figure}
\centering
\includegraphics[width=0.45\textwidth]{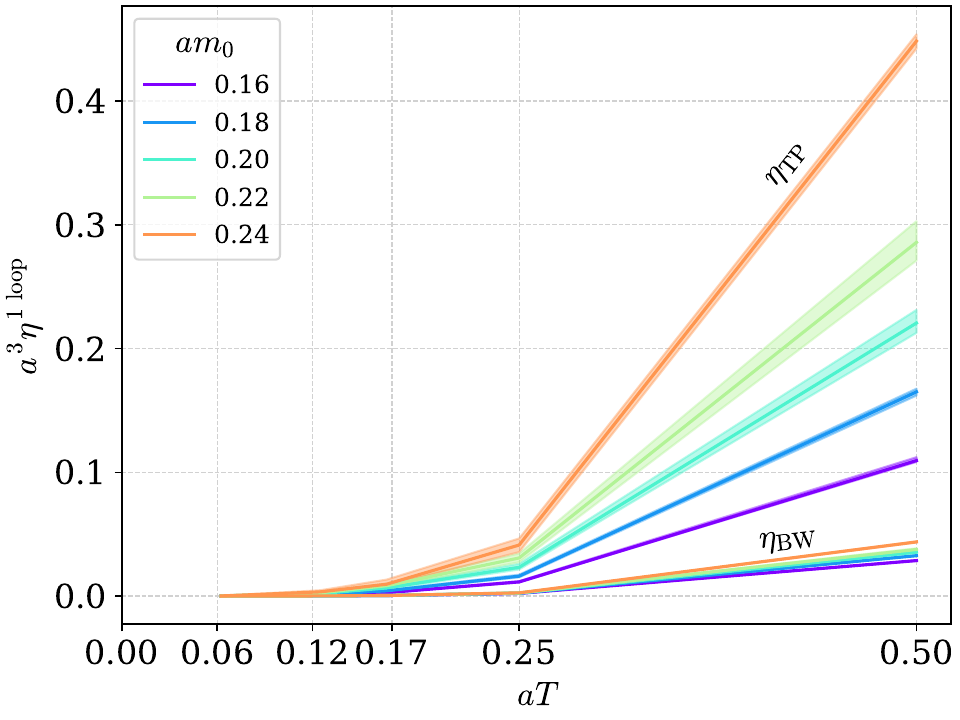}
\includegraphics[width=0.45\textwidth]{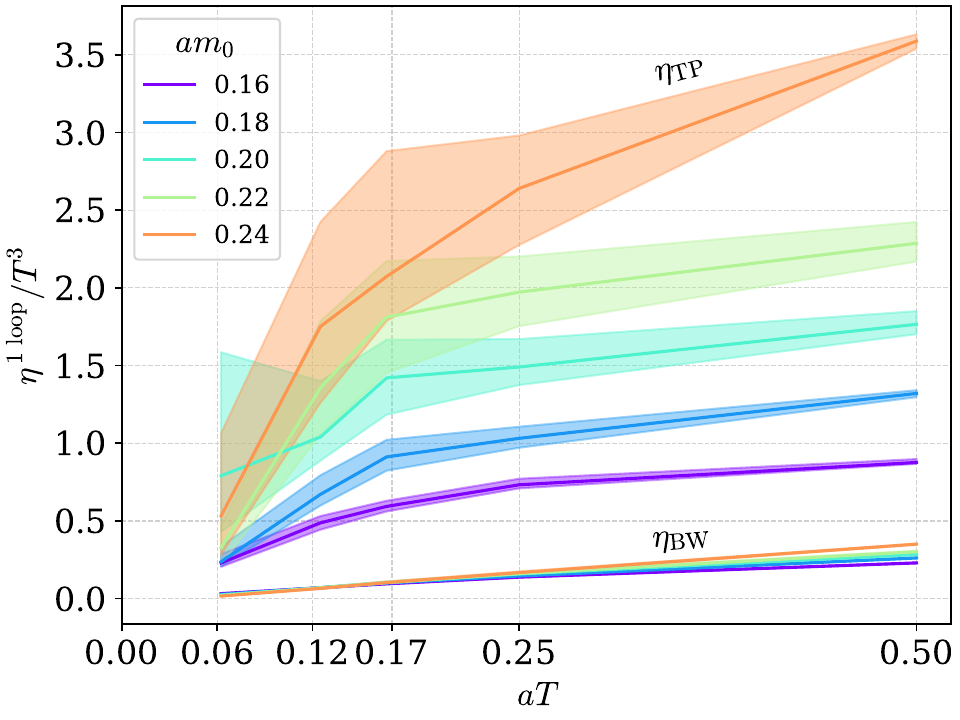}
\caption{One-loop shear viscosity $a^{3}\eta$ (top plot) and dimensionless rescaled shear viscosity $\eta/T^{3}$ (bottom plot) for the thermoparticle (TP) and Breit-Wigner (BW) parametrisations as a function of $aT=1/N_{\tau}$ for different $am_{0}$ and $g_{0}=1.298$. The predictions at the discrete lattice temperatures are joined together for ease of comparison, and the bands correspond to the uncertainties on these predictions from the $a\gamma_{0}$ and $a\Gamma_{0}$ values.}
\label{shear}
\end{figure}

\bigskip\noindent
{\bf{\textit{Calculation of the shear viscosity}}} \\ 
\noindent
With the procedure described above one can now explicitly compute the one-loop shear viscosity in thermoparticle perturbation theory $\etaTP$ by setting $\gamma = \gamma_{0}$ and $m/T = am_{0}N_{\tau}$ in Eq.~\eqref{shear:Dexp} using the extracted damping parameters\footnote{This procedure is valid as long as the simulated spatial lattice volume is not too small, and discretisation effects are minimal. To ensure this is the case we chose lattice parameters such that UV cutoff of the theory $\Lambda = \pi/a$ was significantly higher than the scalar particle mass scale $m$ ($\Lambda/m > 8$), and the lattice size $L$ was larger than $m^{-1}$ ($mL>5$).}. Although the Breit-Wigner propagators did not yield good predictions of the temporal correlator data, we also used the extracted $\Gamma_{0}$ values to compute the corresponding one-loop shear viscosity $\etaBW$ by using Eq.~(3.3) from Ref.~\cite{Lowdon:2021ehf} together with the relativistic Breit-Wigner spectral function defined in Eq.~(2.29) of Ref.~\cite{Ali:2026ehk}. In Fig.~\ref{shear} we show the results, along with the dimensionless rescaled viscosity $\eta/T^{3}$. Note that the error bands in the Breit-Wigner case only show the statistical errors from the uncertainty on $\Gamma_{0}$. Since the Breit-Wigner form does not describe the temporal correlators there is also a much larger systematic error. 

We see immediately from Fig.~\ref{shear} that the thermoparticle prediction for the shear viscosity is an order of magnitude larger than the Breit-Wigner prediction, which is likely because the Breit-Wigner scattering states are unstable as opposed to thermoparticles, and therefore have a suppressed mean free path. The large difference illustrates the importance of working in terms of the correct scattering states. The temperature dependence of $\eta^{\text{1 loop}}_{\text{BW}}/T^{3}$ is displayed in more detail in the appendix. Fig.~\ref{shear} also shows that larger masses $am_{0}$ produce a larger viscosity. This is consistent with physical expectations, since heavier particles tend to have a longer mean free path and deliver more momentum per collision. 

For the temperature dependence there are 3 relevant regimes: 

\begin{enumerate}[label=(\arabic{enumi}), leftmargin=1.2em]

\item At $T\gg m$ we expect $\eta \propto T^3$ as the mass becomes relatively unimportant. The thermoparticle shear viscosity shows this trend: at the lower masses $\etaTP/T^3$ starts levelling off at lower temperatures. This is less pronounced in the Breit-Wigner case.

\item At $T\lesssim m$ we see the thermoparticle shear viscosity dropping more rapidly, and the Breit-Wigner result shows a similar trend (see the appendix).

\item At $T\ll m$ the standard non-relativistic kinetic theory result in Eq.~\eqref{eta:gamma0LowT} implies $\eta/T^3 \propto T^{-5/2}$, hence consistency with Eq.~\eqref{shear:Dexp} would require $\gamma_0 \propto \sqrt{T^3/m}\exp(-m/T)$. We do not see any sign of this behaviour down to $T/m \sim 0.26$.

\end{enumerate} 

\noindent
We also note that the mean free path, which is parametrically related~\cite{Bros:2001zs} to the inverse damping parameter $\gamma^{-1}$, is longer than the size of the lattice by a factor roughly in the range $\sim 2 -60$. This means we cannot rule out finite size effects in this study, particularly in the low-temperature regime. This provides a strong motivation for future studies to investigate larger volumes and lower temperatures. 

\bigskip\noindent
{\bf{\textit{Conclusions}}} \\
In this work we studied the impact that thermoparticle excitations have on in-medium observables, in particular the shear viscosity $\eta$. We compare the thermoparticle predictions for $\eta$ with those obtained assuming the excitations have a Breit-Wigner-type width. In both cases we extract the in-medium damping properties non-perturbatively from lattice correlation function data. We find that the thermoparticle damping can be reliably extracted from the data to a high precision, but not in the Breit-Wigner case, which indicates that thermoparticles provide a more accurate description of the finite-temperature scattering states.

We calculated the shear viscosity using the thermoparticle perturbation theory framework set out in Ref.~\cite{Ali:2026ehk}, which resolves the well-known deficiencies of the standard finite-temperature perturbative approach. Using lattice simulations in massive $\phi^{4}$ theory we computed the one-loop perturbative prediction for $\eta$ in this framework across a range of different temperatures, and underlying zero-temperature particle masses. 

We found that the thermoparticle predictions for the shear viscosity, while generally following the same pattern of dependence on mass and temperature as the Breit-Wigner approach, are an order of magnitude larger. This demonstrates that phenomenologically important observables are highly sensitive to the properties of the thermal scattering states. 

Our findings provide strong motivation for the further investigation of scalar thermoparticles, such as the calculation other in-medium observables, or the determination of thermodynamic potentials like the pressure or entropy density. Thermoparticle perturbation theory can also be applied to more complex field theories, including those with fermions and gauge fields, and this could potentially have significant implications for the understanding of high temperature phenomena across a range of different physical contexts, from heavy ion collisions, to astrophysics and cosmology.

\begin{acknowledgments}
PA, PL, and OW acknowledge support by the Deutsche Forschungsgemeinschaft (DFG, German Research Foundation) through the Collaborative Research Center CRC-TR 211 ``Strong-interaction matter under extreme conditions'' -- Project No. 315477589-TRR 211. MGA acknowledges support from the Alexander von Humboldt Foundation and from the U.S. Department of Energy, Office of Science, Office of Nuclear Physics, under Award No.~\#DE-FG02-05ER41375.
\end{acknowledgments}

\bibliography{refs}

\clearpage
\onecolumngrid
\appendix 
 
\section{Appendix: Lattice damping parameter results}

\begin{figure}[ht!]
\centering   
\includegraphics[width=1.0\textwidth]{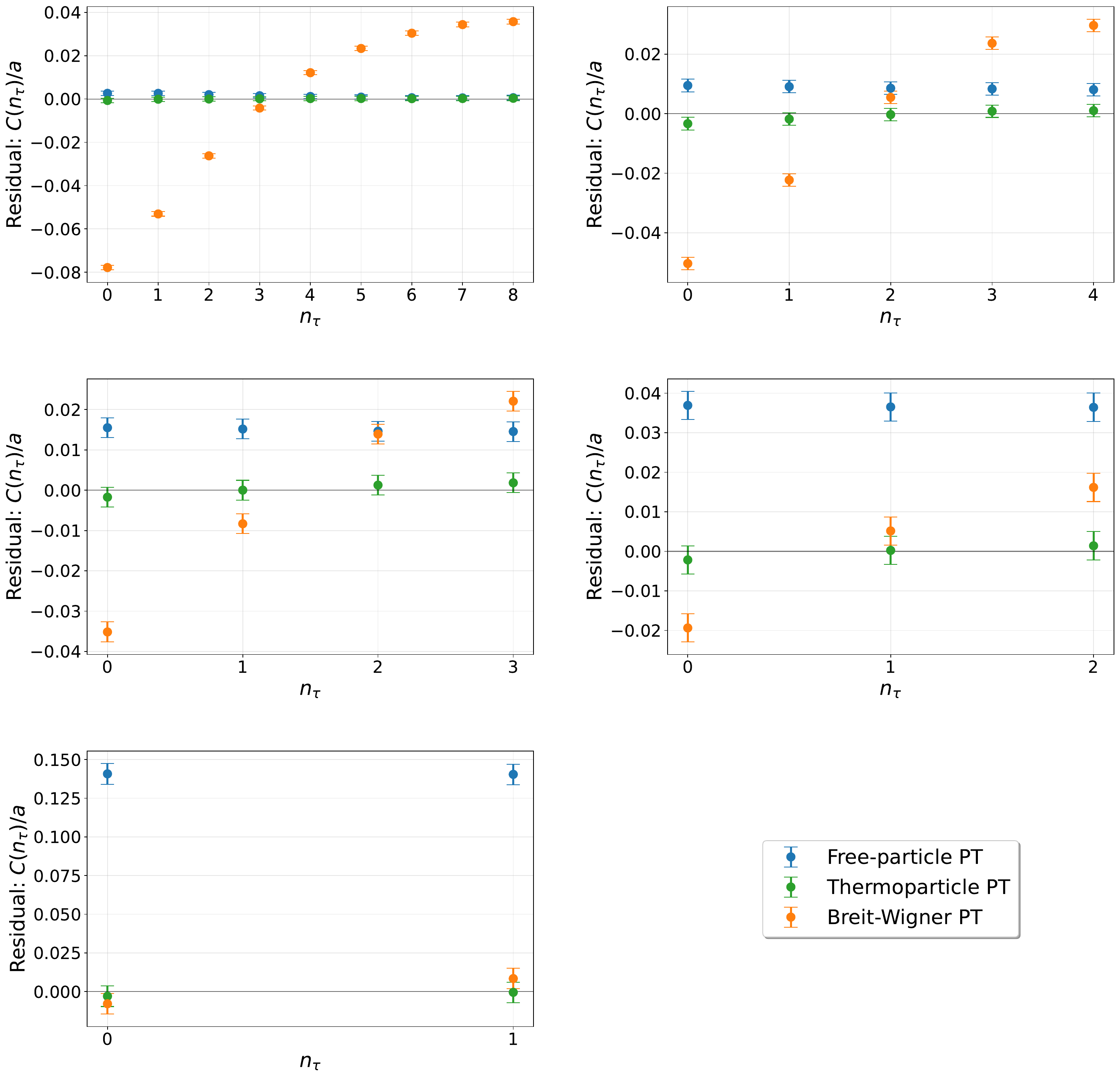}
\caption{Residuals of the two-loop perturbation theory (PT) predictions of the temporal correlator for the free-particle ($a\gamma_{0}=0$), thermoparticle, and Breit-Wigner propagator parametrisations with $(am_{0}=0.2,g_{0}=1.298)$, at $N_{\tau}=16,8,6,4,2$ (top left, top right, middle left, middle right, bottom left). }
\label{temporal:resid}
\end{figure}

\noindent
Table~\ref{tab:gamma0} contains the thermoparticle damping parameter $a\gamma_{0}$, Breit-Wigner width $a\Gamma_{0}$, and their uncertainties, together with the corresponding lattice parameters. As discussed in the main manuscript, although $a\Gamma_{0}$ values could be extracted from the spatial correlator data, the resulting two-loop temporal correlator predictions using these values were not consistent with the lattice data (see Fig.~\ref{temporal:resid}), as was the case in Ref.~\cite{Ali:2026ehk}. By contrast, the thermoparticle temporal correlator predictions using the $a\gamma_{0}$ values provide a very good description of the data. For the smallest mass parameter $am_{0}=0.16$ we started to observe the limitations of extracting the $a\gamma_{0}$ values using spatial correlator predictions at two-loop order, and found the temporal predictions were not as consistent as with the larger $am_{0}$ lattice data. This demonstrates that the statistical precision of the lattice data ($\lesssim 0.5\%$) is reaching a level where higher-order effects need to be taken into account in the extraction of $a\gamma_{0}$. These effects are more pronounced for smaller $am_{0}$ values because the system is more sensitive to dynamical effects. \\

\begin{figure}[h!]
\centering   
\includegraphics[width=0.49\textwidth]{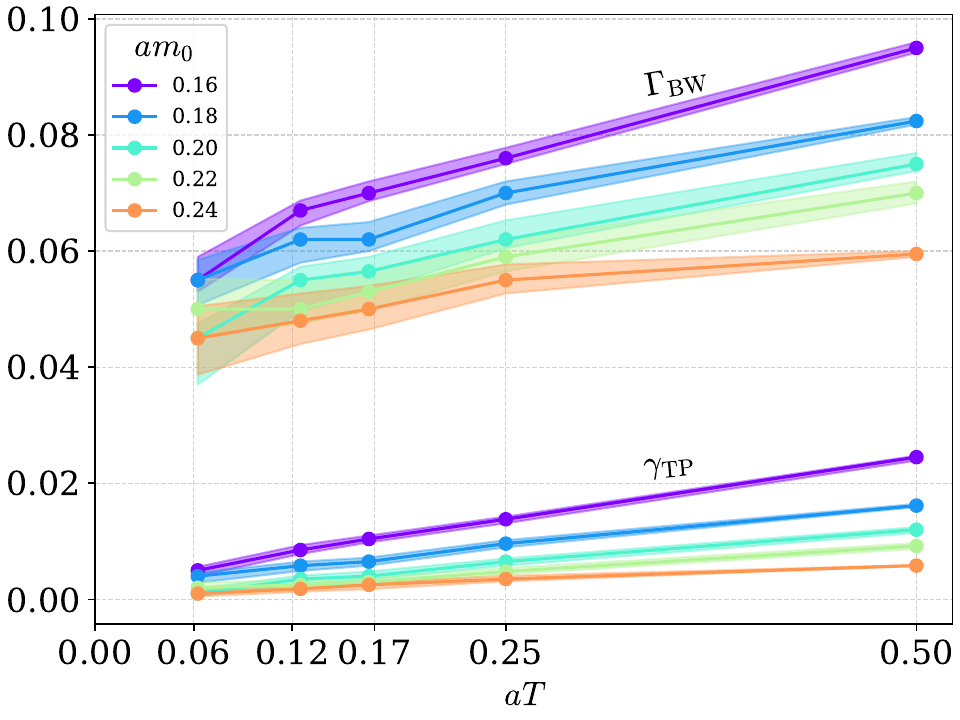}
\includegraphics[width=0.49\textwidth]{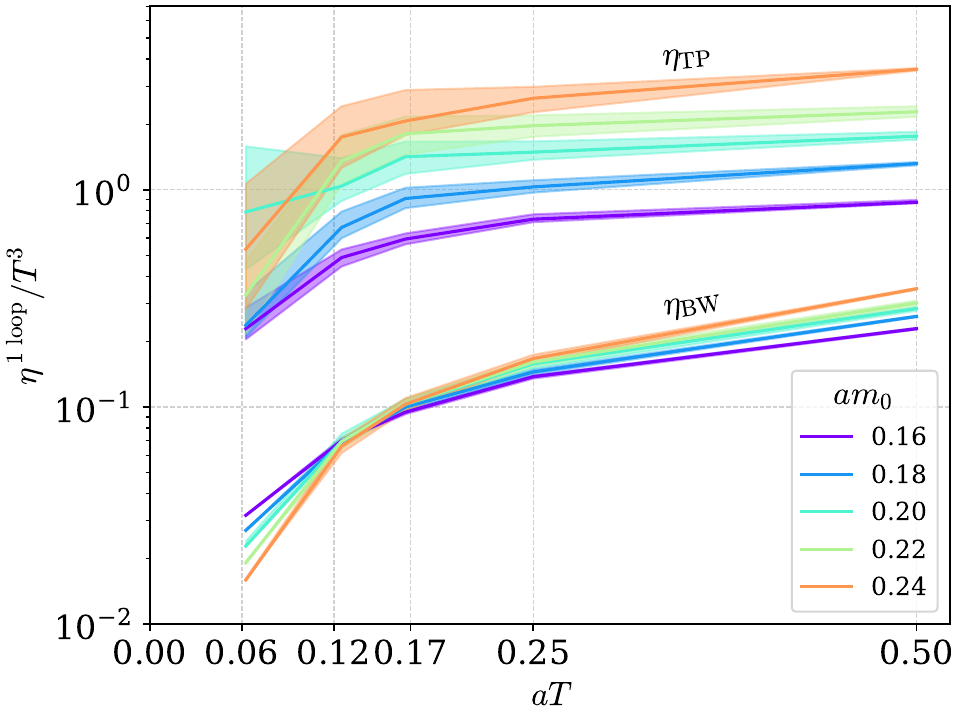}
\caption{Left plot: $a\gamma_{0}$ and $a\Gamma_{0}$ values as a function of the lattice mass and temperature. Right plot: The one-loop $\eta/T^{3}$ predictions for the thermoparticle (TP) and Breit-Wigner (BW) parametrisations. The values of $a\gamma_{0}$, $a\Gamma_{0}$, and the $\eta/T^{3}$ predictions at the discrete lattice temperatures $aT=1/N_{\tau}$ are joined together for ease of comparison.}
\label{gammas:logshear}
\end{figure}

\noindent
The left plot of Fig.~\ref{gammas:logshear} shows the dependence of $a\gamma_{0}$ and $a\Gamma_{0}$ on $1/N_{\tau}$ and $am_{0}$. Both parameters are increasing functions of temperature and suppressed for larger masses, as expected. However, at low temperatures $a\gamma_{0}$ smoothly approaches zero for vanishing temperatures, whereas $a\Gamma_{0}$ looks to display a discontinuous-like behaviour in this regime. In the right plot of Fig.~\ref{gammas:logshear} are the one-loop predictions for $\eta/T^{3}$ for both the thermoparticle and Breit-Wigner parametrisations on a logarithmic scale. With this scale one can see more clearly the order of magnitude difference between the predictions and the temperature dependence of $\etaBW/T^{3}$. For the lowest temperatures one observes that the mass ordering of the Breit-Wigner $\etaBW/T^{3}$ predictions are reversed, in contrast to physical expectations.  \\

\noindent
In Fig.~\ref{temporal:resid} we plot the residuals of the two-loop temporal correlator predictions for the free-particle ($a\gamma_{0}=0$), thermoparticle, and Breit-Wigner propagator parametrisations with $(am_{0}=0.2,g_{0}=1.298)$, at $N_{\tau}=16,8,6,4,2$. The error bars correspond to the difference between the predictions from the central values of $a\gamma_{0}$ and $a\Gamma_{0}$, and the upper and lower statistical errors on the lattice data. One can clearly see that whilst the free-particle prediction is largely consistent for the coldest lattice ($N_{\tau}=16$), these predictions increasingly deteriorate for higher temperatures, as found in Ref.~\cite{Ali:2026ehk}. In the Breit-Wigner case the predictions are inconsistent except on the hottest lattice ($N_{\tau}=2$), whereas the thermoparticle predictions are consistent at all values of $N_{\tau}$. We chose the $(am_{0}=0.2,g_{0}=1.298)$ channel for illustrative purposes, but found this general behaviour to be true across all of the lattice parameters we analysed.      

\begin{table}[h!]   
\center
\small
\setlength{\tabcolsep}{3pt}
\renewcommand{\arraystretch}{1.7}
\begin{tabular}{|c|c|c|c|c|c|} 
\hline
\rule{0pt}{3ex}
$N_{s}^{3} \times N_{\tau}$  & $am_{0}$ & $a\gamma_{0}$ & $a^{3}\etaTP$ & $a\Gamma_{0}$ & $a^{3}\etaBW$    \\[0.5ex]
\hhline{|=|=|=|=|=|=|}
$16^{3} \times 16$    & 0.16 & $0.00500{}^{+0.00060}_{-0.00100}$  & $0.000056{}^{+0.000014}_{-0.000006}$ & $0.05500{}^{+0.00400}_{-0.00200}$  
& $0.00000774{}^{+0.00000004}_{-0.00000000}$   \\
\hline
$16^{3} \times 8$     & 0.16 & $0.00850{}^{+0.00085}_{-0.00070}$  & $0.000952{}^{+0.000085}_{-0.000086}$ & $0.06700{}^{+0.00170}_{-0.00260}$  
& $0.00013674{}^{+0.00000362}_{-0.00000217}$   \\
\hline
$16^{3} \times 6$     & 0.16 & $0.01040{}^{+0.00060}_{-0.00060}$  & $0.002746{}^{+0.000168}_{-0.000149}$ & $0.07000{}^{+0.00200}_{-0.00140}$  
& $0.00043836{}^{+0.00000705}_{-0.00000951}$    \\
\hline
$16^{3} \times 4$     & 0.16 & $0.01380{}^{+0.00045}_{-0.00070}$  & $0.011441{}^{+0.000610}_{-0.000360}$ & $0.07600{}^{+0.00180}_{-0.00100}$  
& $0.00215544{}^{+0.00002553}_{-0.00004418}$     \\
\hline
$16^{3} \times 2$     & 0.16 & $0.02450{}^{+0.00025}_{-0.00060}$  & $0.109492{}^{+0.002742}_{-0.001103}$ & $0.09500{}^{+0.00100}_{-0.00080}$  
& $0.02868120{}^{+0.00023277}_{-0.00028538}$     \\
\hline
$16^{3} \times 16$    & 0.18 & $0.00400{}^{+0.00060}_{-0.00115}$  & $0.000058{}^{+0.000023}_{-0.000008}$ & $0.05500{}^{+0.00350}_{-0.00430}$  
& $0.00000660{}^{+0.00000005}_{-0.00000001}$  \\
\hline
$16^{3} \times 8$     & 0.18 & $0.00580{}^{+0.00070}_{-0.00090}$  & $0.001310{}^{+0.000240}_{-0.000141}$ & $0.06200{}^{+0.00200}_{-0.00400}$  
& $0.00013435{}^{+0.00000650}_{-0.00000287}$   \\
\hline
$16^{3} \times 6$     & 0.18 & $0.00650{}^{+0.00070}_{-0.00070}$  & $0.004221{}^{+0.000510}_{-0.000410}$ & $0.06200{}^{+0.00300}_{-0.00200}$  
& $0.00046209{}^{+0.00002662}_{-0.00003040}$   \\
\hline
$16^{3} \times 4$     & 0.18 & $0.00960{}^{+0.00060}_{-0.00065}$  & $0.016113{}^{+0.001169}_{-0.000947}$ & $0.07000{}^{+0.00200}_{-0.00200}$  
& $0.00226623{}^{+0.00006039}_{-0.00005684}$   \\
\hline
$16^{3} \times 2$     & 0.18 & $0.01615{}^{+0.00030}_{-0.00025}$  & $0.165033{}^{+0.002592}_{-0.003006}$ & $0.08240{}^{+0.00070}_{-0.00060}$  
& $0.03265434{}^{+0.00023156}_{-0.00026585}$   \\
\hline
$16^{3} \times 16$    & 0.20 & $0.00100{}^{+0.00085}_{-0.00050}$  & $0.000193{}^{+0.000193}_{-0.000089}$ & $0.04500{}^{+0.00250}_{-0.00800}$  
& $0.00000559{}^{+0.00000030}_{-0.00000003}$   \\
\hline
$16^{3} \times 8$     & 0.20 & $0.00350{}^{+0.00060}_{-0.00090}$  & $0.002031{}^{+0.000703}_{-0.000297}$ & $0.05500{}^{+0.00230}_{-0.00530}$  
& $0.00013599{}^{+0.00001108}_{-0.00000405}$   \\
\hline
$16^{3} \times 6$     & 0.20 & $0.00400{}^{+0.00080}_{-0.00059}$  & $0.006576{}^{+0.001137}_{-0.001095}$ & $0.05650{}^{+0.00250}_{-0.00360}$  
& $0.00047613{}^{+0.00002795}_{-0.00001722}$   \\
\hline
$16^{3} \times 4$     & 0.20 & $0.00650{}^{+0.00055}_{-0.00070}$  & $0.023287{}^{+0.002809}_{-0.001816}$ & $0.06200{}^{+0.00330}_{-0.00150}$  
& $0.00246905{}^{+0.00005671}_{-0.00011518}$   \\
\hline
$16^{3} \times 2$     & 0.20 & $0.01200{}^{+0.00045}_{-0.00055}$  & $0.220661{}^{+0.010593}_{-0.007971}$ & $0.07500{}^{+0.00190}_{-0.00120}$  
& $0.03550035{}^{+0.00056152}_{-0.00085270}$   \\
\hline
$16^{3} \times 16$    & 0.22 & $0.00200{}^{+0.00100}_{-0.00060}$  & $0.000080{}^{+0.000034}_{-0.000027}$ & $0.05000{}^{+0.00520}_{-0.00450}$ 
& $0.00000468{}^{+0.00000008}_{-0.00000001}$   \\
\hline
$16^{3} \times 8$     & 0.22 & $0.00250{}^{+0.00070}_{-0.00060}$  & $0.002650{}^{+0.000837}_{-0.000580}$ & $0.05000{}^{+0.00500}_{-0.00250}$  
& $0.00013531{}^{+0.00000566}_{-0.00000954}$   \\
\hline
$16^{3} \times 6$     & 0.22 & $0.00300{}^{+0.00074}_{-0.00050}$  & $0.008385{}^{+0.001677}_{-0.001659}$ & $0.05300{}^{+0.00370}_{-0.00320}$  
& $0.00047808{}^{+0.00002698}_{-0.00002709}$   \\
\hline
$16^{3} \times 4$     & 0.22 & $0.00480{}^{+0.00060}_{-0.00050}$  & $0.030817{}^{+0.003582}_{-0.003423}$ & $0.05900{}^{+0.00300}_{-0.00250}$  
& $0.00251653{}^{+0.00010402}_{-0.00011332}$   \\
\hline
$16^{3} \times 2$     & 0.22 & $0.00920{}^{+0.00050}_{-0.00052}$  & $0.285830{}^{+0.017118}_{-0.014729}$ & $0.07000{}^{+0.00200}_{-0.00180}$  
& $0.03765575{}^{+0.00097054}_{-0.00102075}$   \\
\hline
$16^{3} \times 16$    & 0.24 & $0.00100{}^{+0.00090}_{-0.00050}$  & $0.000130{}^{+0.000130}_{-0.000062}$ & $0.04500{}^{+0.00550}_{-0.00630}$  
& $0.00000394{}^{+0.00000002}_{-0.00000005}$   \\
\hline
$16^{3} \times 8$     & 0.24 & $0.00180{}^{+0.00070}_{-0.00050}$  & $0.003420{}^{+0.001710}_{-0.000957}$ & $0.04800{}^{+0.00470}_{-0.00400}$  
& $0.00012878{}^{+0.00000951}_{-0.00000906}$   \\
\hline
$16^{3} \times 6$     & 0.24 & $0.00250{}^{+0.00040}_{-0.00075}$  & $0.009599{}^{+0.004113}_{-0.001323}$ & $0.05000{}^{+0.00400}_{-0.00350}$  
& $0.00047687{}^{+0.00003201}_{-0.00003115}$   \\
\hline
$16^{3} \times 4$     & 0.24 & $0.00350{}^{+0.00056}_{-0.00040}$  & $0.041245{}^{+0.005321}_{-0.005688}$ & $0.05500{}^{+0.00270}_{-0.00230}$  
& $0.00261193{}^{+0.00010750}_{-0.00011490}$   \\
\hline
$16^{3} \times 2$     & 0.24 & $0.00582{}^{+0.00008}_{-0.00007}$  & $0.448484{}^{+0.005459}_{-0.006080}$ & $0.05950{}^{+0.00050}_{-0.00050}$  
& $0.04376611{}^{+0.00036463}_{-0.00035850}$   \\
\hline
\end{tabular}
\caption{Values of $a\gamma_{0}$, $a\Gamma_{0}$ and their uncertainties, together with the lattice parameters and corresponding one-loop shear viscosity predictions.}
\label{tab:gamma0}
\end{table} 

\end{document}